\documentclass[aps,prl,reprint,10pt,raggedbottom,superscriptaddress,nofootinbib]{revtex4-2}
\usepackage{amsmath,amssymb,amsthm,microtype}
\usepackage[colorlinks=true,linkcolor=blue,citecolor=blue,urlcolor=blue]{hyperref}
\hypersetup{pdftitle={Optimal lengths of permutation-invariant quantum codes},pdfauthor={Yu-Xuan Zhang and Jing-Ling Chen}}
\makeatletter
\let\auto@bib@innerbib\@empty
\makeatother
\newtheorem{theorem}{Theorem}
\DeclareMathOperator{\Tr}{Tr}
\DeclareMathOperator{\Sym}{Sym}
\newcommand{\id}{\mathbb I}
\newcommand{\ket}[1]{\lvert #1\rangle}
\newcommand{\bra}[1]{\langle #1\rvert}
\begin{document}
\title{Optimal lengths of permutation-invariant quantum codes}
\author{Yu-Xuan Zhang}
\affiliation{School of Physics, Nankai University, Tianjin 300071, People's Republic of China}
\author{Jing-Ling Chen}
\email{chenjl@nankai.edu.cn}
\affiliation{Theoretical Physics Division, Chern Institute of Mathematics, Nankai University, Tianjin 300071, People's Republic of China}
\date{\today}
\begin{abstract}
Permutation-invariant quantum codes use the completely symmetric subspace to protect quantum information. This symmetry makes the encoding insensitive to particle exchange and permits recovery from particle loss without identifying the lost positions. A central question is how many particles are required for a given code distance and local dimension. We prove that, for fixed logical dimension, the minimum length at distance $d$ is of order $d+d^2/(q-1)$, where $q$ is the local Hilbert-space dimension. To establish the lower bound, we convert the Knill--Laflamme conditions into a differential identity and estimate the resulting terms. For the upper bound, we obtain the construction by concatenating an ordinary outer code with a symmetric inner code.
\end{abstract}

\maketitle
\raggedbottom

\emph{Introduction.---}
Quantum error correction protects quantum information by encoding it into a larger physical system. The early constructions of Shor and Steane showed that a logical qubit could be recovered after an arbitrary error on any one of the physical qubits~\cite{Shor,Steane}. Knill and Laflamme subsequently established a general criterion for exact recovery from a prescribed set of errors~\cite{KnillLaflamme1997}. A central question, then, is how the encoding capabilities of a physical system depend on its size. Quantum coding bounds establish the existence of code families whose distance grows linearly with the number of particles~\cite{CalderbankShor,Calderbank1998}.

In studying exchange errors in interacting qubits, Ruskai constructed a nine-qubit code that corrects any single-qubit error and whose codewords are invariant under particle exchange~\cite{Ruskai2000}. Codes whose code spaces lie in the completely symmetric subspace are called permutation-invariant codes. This choice of code space simplifies recovery from particle loss. For a fixed number of losses, the state of the remaining particles is independent of which particles were lost. If the code can correct that many erasures, the same recovery therefore works even when the loss positions are unknown~\cite{Grassl1997,OuyangDeletion,Shibayama}. An important question for these codes is how to bound their length. Given the logical dimension, the local dimension, and the required distance, how many particles suffice, and how many are necessary?

The simplest case is that of one logical qubit encoded in physical qubits. Pollatsek and Ruskai showed that seven qubits suffice to correct an arbitrary single-qubit error~\cite{Pollatsek2004}. Ouyang then generalized the nine-qubit construction to protect one logical qubit against errors on any $t$ of $(2t+1)^2$ physical qubits~\cite{Ouyang2014}. His codewords are superpositions of Dicke states~\cite{Dicke1954} with excitation numbers spaced by $2t+1$. The Dicke basis of $n$ qubits spans the spin-$n/2$ space~\cite{Gross}, which is also realized as the ground space of the spin-$1/2$ Heisenberg ferromagnet~\cite{OuyangFerro}.

Ouyang further generalized his qubit codes to $q$-level particles and higher logical dimensions using a polynomial construction~\cite{Ouyang2017}. In this setting, a Dicke state can be labeled by one of the $\binom{n+q-1}{q-1}$ possible distributions of $n$ particles among $q$ internal levels. It corresponds to the Fock state in which $n$ bosons are distributed among $q$ modes in the same way~\cite{Chuang,AydinAlbert}. Returning to the qubit case, Aydin, Alekseyev, and Barg constructed a family that corrects $t$ errors with $4t^2+2t+1$ qubits and gave a separate nineteen-qubit code for two errors~\cite{Aydin2024}. More recently, Aydin, Albert, and Barg used the geometry of occupation vectors to obtain codes whose distance grows nearly linearly with $n$ when $q=n$~\cite{AydinAlbert}. Elimelech, Aydin, and Barg subsequently attained linear distance with $q$ proportional to $n$~\cite{Elimelech}.

These constructions give upper bounds on the required length, while lower bounds generally come from results for unrestricted quantum codes. It thus remains open whether quadratic length is also necessary for qubits and how the minimum length scales for qudits.

In this Letter, we determine the order of the minimum length for every local dimension $q\ge2$. With the logical dimension fixed, the minimum number of particles required for distance $d$ is of order $d+d^2/(q-1)$. To prove the lower bound, we convert the Knill--Laflamme conditions into a differential identity and use it to derive an inequality relating the code length to the code distance. For qubits, this gives the quadratic lower bound $n\ge 2t^2+3t+2$ for correcting $t\ge1$ arbitrary errors. The distance bound also certifies the minimum length of seven qubits for single-error correction~\cite{Pollatsek2004} and the maximum distance of five at length nineteen~\cite{Aydin2024}. The upper bound is obtained by concatenating an ordinary outer code with a symmetric inner code and embedding the concatenated code in the completely symmetric subspace. We show that the length of the embedded code is the product of the two component lengths. By choosing the component codes according to the local dimension and the target distance, we attain the lower bound up to a constant factor. This establishes the optimal scaling of the minimum length for fixed logical dimension $K$.

This Letter is organized as follows. We first state the main theorem and show how the error-correction conditions simplify for permutation-invariant codes. Then, we derive the lower bound on the code length and give the construction for the upper bound. Finally, we make the physical discussion and outlook.

\begin{theorem}\label{thm:main}
Let $n_{\min}(q,K,d)$ denote the minimum length of a permutation-invariant quantum code with local dimension $q$, logical dimension $K$, and distance at least $d$. For every fixed $K\ge2$,
\begin{equation}
n_{\min}(q,K,d)=\Theta_K\!\left(d+\frac{d^2}{q-1}\right),
\qquad q,d\ge2,
\label{eq:order}
\end{equation}
where the implicit constants depend only on $K$. 
\end{theorem}

\emph{Error-correction condition and its reduction.---}
Let $\{\ket{\psi_a}\}_{a=1}^K$ be an orthonormal basis of a quantum code $\mathcal C$. By the Knill--Laflamme condition~\cite{KnillLaflamme1997}, a set of errors $\{E_\mu\}$ is exactly correctable on $\mathcal C$ if and only if
\begin{equation}
\bra{\psi_a}E_\mu^\dagger E_\nu\ket{\psi_b}=c_{\mu\nu}\delta_{ab}, \label{eq:kl}
\end{equation}
where $c_{\mu\nu}$ are constants independent of $a$ and $b$. Define the encoding isometry $V$ by $V\ket a=\ket{\psi_a}$. If $V^\dagger E V=c_E\id_K$ for some scalar $c_E$, we say that the code detects $E$. By Eq.~\eqref{eq:kl}, correcting $\{E_\mu\}$ is equivalent to detecting all error products $E=E_\mu^\dagger E_\nu$. The code has distance at least $d$ precisely when it detects every operator on fewer than $d$ particles.

In the permutation-invariant case, we restrict $\mathcal C$ to the completely symmetric subspace $\Sym^n(\mathbb C^q)$, where $n$ is the number of particles and $q$ is the number of internal levels per particle. By permutation invariance, it suffices for each $k<d$ to consider an arbitrary operator $E$ on the first $k$ particles. Its matrix element $\bra{\psi_a}(E\otimes\id)\ket{\psi_b}$ equals $\Tr[E\,\Tr_{n-k}(\ket{\psi_b}\bra{\psi_a})]$. In its detection form, Eq.~\eqref{eq:kl} requires this matrix element to equal $c_E\delta_{ab}$. Imposing this equality for every $E$ gives the equivalent condition
\begin{equation}
\Tr_{n-k}(\ket{\psi_b}\bra{\psi_a})=\delta_{ab}\rho_k,\qquad k=0,\ldots,d-1. \label{eq:marginal}
\end{equation}
Here $\rho_k$ is the common reduced state on the first $k$ particles~\cite{Grassl1997}.

Choose an orthonormal basis $\{\ket{e_\alpha}\}_{\alpha=1}^q$ of the single-particle space. For $z\in\mathbb C^q$, write $\ket z=\sum_\alpha z_\alpha\ket{e_\alpha}$ and $\ket{z^k}=\ket z^{\otimes k}$. When $|z|=1$, $\ket{z^n}$ is a normalized coherent state~\cite{Arecchi1972,Perelomov1972}. Define
\begin{equation}
Q(z)=V^\dagger\ket{z^n}\bra{z^n}V,\quad p=\Tr Q,\quad A=Q-\frac pK\id_K.
\label{eq:overlap}
\end{equation}
In the logical basis, $\bra a Q\ket b=\langle\psi_a|z^n\rangle\langle z^n|\psi_b\rangle$. Interchanging the two factors and summing the diagonal elements, we obtain $p=\bra{z^n}P\ket{z^n}$, where $P=VV^\dagger$ is the projector onto $\mathcal C$. Hence the matrix elements of $A(z)$ are
\begin{equation}
A_{ab}(z)=\bra{z^n}\left(\ket{\psi_b}\bra{\psi_a}-\frac{\delta_{ab}}K P\right)\ket{z^n}.
\label{eq:traceless}
\end{equation}
Writing $P=\sum_{j=1}^K\ket{\psi_j}\bra{\psi_j}$ and averaging the diagonal reductions in Eq.~\eqref{eq:marginal}, we obtain $\rho_k=(\Tr_{n-k}P)/K$. Thus Eq.~\eqref{eq:marginal} holds if and only if, for every $a,b$ and $k<d$, tracing out $n-k$ particles from $\ket{\psi_b}\bra{\psi_a}-\delta_{ab}P/K$ gives the zero operator on the remaining $k$ particles.

Now we can convert this partial-trace condition into a differential identity for $A(z)$. Write $z_\alpha=x_\alpha+iy_\alpha$ and factor the Euclidean Laplacian as $\Delta=\sum_\alpha(\partial_{x_\alpha}+i\partial_{y_\alpha})(\partial_{x_\alpha}-i\partial_{y_\alpha})$. In the matrix element $A_{ab}(z)$, the right factor replaces each $\ket z$ in turn by $2\ket{e_\alpha}$, and the left factor acts in the same way on the bra. By permutation invariance, we may make both replacements on the first particle and multiply by $n^2$. Summing over $\alpha$ then replaces the physical operator in Eq.~\eqref{eq:traceless} by its partial trace over that particle. This leaves $4n^2$ times the matrix element of the reduced operator in $\ket{z^{n-1}}$. Since the reduced operator is again supported on the completely symmetric subspace, we can repeat the calculation to obtain
\begin{equation}
\frac{\Delta^{n-k}A_{ab}(z)}{4^{n-k}(n!/k!)^2}
=\bra{z^k}\Tr_{n-k}\!\left(\ket{\psi_b}\bra{\psi_a}-\frac{\delta_{ab}}K P\right)\ket{z^k},
\label{eq:trace}
\end{equation}
where we set $\ket{z^0}=1$. By Eq.~\eqref{eq:marginal}, the partial trace in Eq.~\eqref{eq:trace} vanishes for every $a,b$ when $k<d$. Hence $\Delta^{n-k}A(z)=0$ for all $z\in\mathbb C^q$ and $k=0,\ldots,d-1$. Because $z$ is arbitrary, the converse also holds.

Each entry of $A(z)$ in Eq.~\eqref{eq:traceless} is a homogeneous polynomial of degree $n$ in $z$ and $n$ in $\bar z$. Writing $r=|z|$, we therefore have $A(z)=r^{2n}\sum_{\ell=0}^n A_\ell(z/r)$, where $A_\ell$ is the spherical harmonic component of degree $2\ell$ on the unit sphere~\cite{Axler2001}. Applying $\Delta$ successively to $A(z)$ and noting that $r^{2\ell}A_\ell(z/r)$ is a harmonic polynomial, we can expand $\Delta^{n-k}A(z)$ term by term. At $r=1$, the calculation in the Supplemental Material gives
\[
\Delta^{n-k}A(z)=\sum_{\ell=0}^k\left[\prod_{m=k+1}^n4(m-\ell)(m+\ell+q-1)\right]A_\ell(z).
\]
Comparing this sum with the differential condition at $k=0$ gives $A_0=0$. At each subsequent $k<d$, only the term in $A_k$ remains, and its positive coefficient forces $A_k=0$. These equalities also suffice for the differential condition, since $\Delta^{n-k}$ maps every term with $\ell\ge d$ to zero when $k<d$. Thus the code has distance at least $d$ if and only if, on the unit sphere,
\begin{equation}
A_0=\cdots=A_{d-1}=0,\qquad A(z)=\sum_{\ell=d}^n A_\ell(z).
\label{eq:cutoff}
\end{equation}
The code distance is therefore the smallest $\ell$ for which $A_\ell\ne0$. For qubits, this index is the spin multipole order on the Bloch sphere~\cite{Giraud}. A related criterion gives the distance as the first weight at which the coefficients of the two normalized quantum weight enumerators differ~\cite{ShorLaflamme,RainsEnum}.

\emph{Length lower bound.---}
We now use Eq.~\eqref{eq:cutoff} to estimate the integral of the squared gradient of $A$ on the unit sphere $S^{2q-1}$. Let $\nabla_S$ and $\Delta_S$ denote the gradient and Laplacian on this sphere. In the logical basis, $\Tr|\nabla_S A|^2=\sum_{a,b}|\nabla_S A_{ab}|^2$. Integrating by parts and using the eigenvalues of $-\Delta_S$, we obtain
\begin{eqnarray}
\int\Tr|\nabla_S A|^2\,d\mu&=&4\sum_{\ell=d}^n\ell(\ell+q-1)\int\Tr A_\ell^2\,d\mu\nonumber\\
&\ge&4\frac{K-1}{K}d(d+q-1)\int p^2\,d\mu, \label{eq:spectral}
\end{eqnarray}
where $d\mu$ is the uniform probability measure on the sphere. The outer product in Eq.~\eqref{eq:overlap} satisfies $Q^2=pQ$, giving $\Tr A^2=\Tr Q^2-p^2/K=(K-1)p^2/K$ in the last line.

To relate the distance to the code length, we now bound the same integral using the product form of $\ket{z^n}$. Since $A=Q-p\id_K/K$ and $\Tr Q=p$, the integrand is $\Tr|\nabla_S Q|^2-|\nabla_S p|^2/K$. We compute the spherical gradient of $Q$ from its Euclidean gradient $\nabla Q$. Differentiating the outer product in Eq.~\eqref{eq:overlap} and using $\partial_{y_\alpha}\ket{z^n}=i\partial_{x_\alpha}\ket{z^n}$ gives
\[
\Tr|\nabla Q|^2=4p\sum_\alpha\big\|V^\dagger\partial_{x_\alpha}\ket{z^n}\big\|^2=p\Delta p .
\]
In the last equality, $\Delta p$ is four times the sum of squared norms above. At $r=1$, the radial component of $\nabla Q$ contributes $4n^2p^2$ to $\Tr|\nabla Q|^2$, since homogeneity gives $\partial_r Q=2nQ$. Subtracting the radial contribution and using $\int p\Delta_S p\,d\mu=-\int|\nabla_S p|^2\,d\mu$, we obtain
\begin{multline}
\int\Tr|\nabla_S A|^2\,d\mu=\int\!\left[p\Delta p-4n^2p^2-\frac{1}{K}|\nabla_S p|^2\right]d\mu\\
=4n(q-1)\int p^2\,d\mu-\frac{K+1}{K}\int|\nabla_S p|^2\,d\mu. \label{eq:identity}
\end{multline}

Comparing the coefficients of $\int p^2\,d\mu$ in Eqs.~\eqref{eq:spectral} and \eqref{eq:identity}, we obtain $n(q-1)\ge\frac{K-1}{K}d(d+q-1)$. To rule out equality, we show that $p$ is nonconstant on the unit sphere. If $p=c$ there, homogeneity gives $\bra{z^n}P\ket{z^n}=c\langle z^n|z^n\rangle$ for every $z\in\mathbb C^q$. These matrix elements determine $P$ on the completely symmetric subspace, so $P=c\id$ there. Since $P$ is a nonzero projector, $c=1$ and the code space would be all of $\Sym^n(\mathbb C^q)$. In particular, for orthogonal unit vectors $u,v$, both $\ket{u^n}$ and $\ket{v^n}$ would be code states. Their one-particle reduced states $\ket u\bra u$ and $\ket v\bra v$ are distinct, contrary to Eq.~\eqref{eq:marginal}. Thus $p$ is nonconstant, and we obtain the strict length bound
\begin{equation}
n>\frac{K-1}{K}\left(d+\frac{d^2}{q-1}\right),\qquad q,K,d\ge2. \label{eq:strict}
\end{equation}

For one logical qubit encoded in physical qubits, $K=q=2$. Since $n$ and $d(d+1)/2$ are integers, Eq.~\eqref{eq:strict} gives
\begin{equation}
n\ge\frac{d(d+1)}{2}+1,\qquad d\ge2. \label{eq:qubit}
\end{equation}
This bound excludes lengths below four at distance two and below seven at distance three. The four-qubit code of Hagiwara and Nakayama~\cite{Hagiwara2020} and the seven-qubit code of Pollatsek and Ruskai~\cite{Pollatsek2004} therefore attain the minimum lengths. The nineteen-qubit code of Aydin, Alekseyev, and Barg~\cite{Aydin2024} attains distance five. This is the maximum distance at that length, since distance six requires at least twenty-two qubits.

\emph{Construction of the length upper bound.---}
Consider a $K$-dimensional code of distance $D$ on $r$ qubits. We encode each of these qubits in a symmetric code of length $m$ and distance at least $s$. We call the first code the outer code and the second the inner code. The resulting state of $n=rm$ qubits is invariant under permutations within each block of $m$ qubits.

The inner code lies in $\Sym^m(\mathbb C^2)$, which is spanned by the normalized Dicke states $\ket{D_v^m}$ with $v$ excitations~\cite{Dicke1954}. The encoded state of the $r$ blocks can therefore be expanded in products of these basis states. In each product, the factor $\ket{D_{v_j}^m}$ in block $j$ has occupations $m-v_j$ and $v_j$. By assigning a separate pair of internal levels to each block, we can embed products of Dicke states in $\Sym^n(\mathbb C^q)$ through the map
\begin{equation}
J\!\left(\bigotimes_{j=1}^r\ket{D_{v_j}^m}\right)=\ket{m-v_1,v_1,\ldots,m-v_r,v_r}. \label{eq:map}
\end{equation}
The ket on the right denotes the normalized symmetric state with these occupations. Since each of the $r$ blocks uses its own pair of internal levels, the construction requires $2r\le q$. Distinct products of Dicke basis states map to orthogonal occupation states, so $J$ is an isometry. For an outer codeword $\ket\phi$, $J$ embeds the $r$ encoded blocks to give the final codeword $W\ket\phi$, where $V_{\rm in}$ is the inner encoding isometry and $W=JV_{\rm in}^{\otimes r}$.

To see which errors the embedded code detects, consider an arbitrary operator on $w$ of the $n$ particles. By permutation invariance, we may take these to be the first $w$ particles. By linearity, it suffices to consider $E=\ket{\alpha_1\cdots\alpha_w}\bra{\beta_1\cdots\beta_w}\otimes\id$. Between symmetric $n$-particle states $\ket{\Psi}$ and $\ket{\Phi}$, its matrix element is
\begin{equation}
\bra{\Psi}E\ket{\Phi}=\frac{1}{(n)_w}\bra{\Psi}a_{\alpha_1}^\dagger\cdots a_{\alpha_w}^\dagger a_{\beta_w}\cdots a_{\beta_1}\ket{\Phi}, \label{eq:symmetric-error}
\end{equation}
where $a_\beta$ is the annihilation operator for level $\beta$, and $(n)_w=n(n-1)\cdots(n-w+1)$ with $(n)_0=1$. The prefactor $1/(n)_w$ follows from the contraction identity for symmetric $k$-particle states, $(\bra\beta\otimes\id)\ket{\Phi_k}=a_\beta\ket{\Phi_k}/\sqrt{k}$, and its adjoint.

In Eq.~\eqref{eq:symmetric-error}, take $\ket{\Psi}=W\ket{a_1\cdots a_r}$ and $\ket{\Phi}=W\ket{b_1\cdots b_r}$. The left-hand side is then a matrix element of $W^\dagger E W$ in the product basis of the outer qubits. Since each block occupies its own pair of levels in Eq.~\eqref{eq:map}, the matrix element on the right factors over the blocks. Using the same relation within each block, with $(m,w_j)$ in place of $(n,w)$, we obtain
\begin{equation}
W^\dagger E W=\frac{\prod_{j=1}^r(m)_{w_j}}{(n)_w}\bigotimes_{j=1}^r\bigl(V_{\rm in}^\dagger E_jV_{\rm in}\bigr), \label{eq:fact}
\end{equation}
where $E_j$ is the corresponding matrix unit on the $w_j$ affected qubits of block $j$, with $E_j=\id$ when $w_j=0$.

In Eq.~\eqref{eq:fact}, a block with $w_j<s$ contributes a scalar multiple of $\id_2$, since the inner code detects $E_j$. The product can therefore act nontrivially only on outer qubits whose blocks contain at least $s$ affected particles. When $w<sD$, there are fewer than $D$ such qubits, so the outer code detects the product. By linearity, the embedded code detects every operator on fewer than $sD$ particles and has distance at least $sD$.

We now choose the component codes for a prescribed distance $d$.  For every $r\ge r_0$, there exists a binary stabilizer code on $r$ qubits of dimension at least $K$ and distance $D\ge cr$, where $c>0$ and $r_0$ depend only on $K$~\cite{CalderbankShor,Calderbank1998}. We take a $K$-dimensional subspace as the outer code. Its distance is still at least $D$, so an inner distance of $s=\lceil d/D\rceil$ suffices. Ouyang's symmetric construction encodes one qubit with distance at least $s$ in $m=s^2$ qubits~\cite{Ouyang2014,Ouyang2017}. With this inner code, the total length is $n=r\lceil d/D\rceil^2$.

It remains to choose the outer length $r$ for the given local dimension $q$ and target distance $d$. For $q\ge2r_0$, we take $r=\min\{\lfloor q/2\rfloor,r_0+\lceil d/c\rceil\}$. If the available pairs of levels permit $r=r_0+\lceil d/c\rceil$, the outer code alone has $D\ge cr\ge d$. Then $s=1$ and $n=r=O_K(d)$. Otherwise we use all $r=\lfloor q/2\rfloor$ pairs. In this case $r=O_K(d)$ and $r\ge(q-1)/2$, so using $D\ge cr$ in the preceding expression for the length gives
\begin{equation}
n\le r\left(1+\frac{d}{cr}\right)^2
=O_K\!\left(d+\frac{d^2}{q-1}\right). \label{eq:construction}
\end{equation}
For $2\le q<2r_0$, fewer than $r_0$ pairs are available, and we use Ouyang's symmetric code directly on two internal levels~\cite{Ouyang2017}. At logical dimension $K$ and target distance $d$, its length is $(K-1)d^2$, which is $O_K(d^2/(q-1))$ in this range. Together with Eq.~\eqref{eq:strict}, this proves Theorem~\ref{thm:main}.

\emph{Discussion.---}
In this work, we have determined how the local dimension affects the minimum length of a permutation-invariant quantum code. At fixed logical dimension, the minimum number of particles needed for distance $d$ is of order $d+d^2/(q-1)$.
Thus the quadratic dependence on $d$ in known qubit constructions is necessary. When $1\ll q\ll d$, the minimum length is of order $d^2/q$.

To prove this result, we convert the K-L condition into a differential identity for $A$. The first nonzero harmonic order of $A$ is then shown to equal the code distance, giving a lower bound on $\int\Tr|\nabla_S A|^2\,d\mu$. A direct expansion gives an upper bound on the same integral in terms of $n$. Comparing the two yields the length lower bound. The matching construction concatenates an ordinary outer code with a symmetric inner code. Using a separate pair of levels for each inner block gives a completely symmetric encoding whose distance is at least the product of the two component distances. With more level pairs available, we can use an outer code of greater distance and shorten the inner blocks.

The length bound also determines how many particles can be lost from a bosonic memory. In this setting, a code of length $n$ uses $n$ bosons in $q$ modes, and distance at least $d$ is equivalent to correcting the loss of any $d-1$ particles. With at most $N$ particles available and the logical dimension fixed, Eq.~\eqref{eq:order} therefore gives a maximum number of correctable losses of order $\min\{N,\sqrt{N(q-1)}\}$. At fixed $q$, this maximum grows as $\sqrt N$. Correcting a number of losses proportional to $N$ is possible precisely when the number of modes grows at least linearly with $N$. In the construction of Eq.~\eqref{eq:map}, each pair of modes initially contains $m$ particles. Measuring the remaining total occupation of a pair gives the number lost from that block without resolving the occupations of the two modes separately.

In future research, the harmonic condition could guide the search for short codes. At fixed $n,q,K$, the sum $\sum_{\ell=0}^{d-1}\int\Tr A_\ell^2\,d\mu$ depends only on the code space and vanishes precisely when the code has distance at least $d$. Minimizing this sum over orthonormal codewords could yield candidates for an exact check using Eq.~\eqref{eq:marginal}. A positive lower bound on the minimum would rule out distance $d$ at that length.

For qubits, the leading coefficient of the minimum length remains open. When one logical qubit is protected against $t\ge1$ arbitrary errors, Eq.~\eqref{eq:qubit} and the construction of Aydin, Alekseyev, and Barg~\cite{Aydin2024} give
\begin{equation}
2t^2+3t+2\le n_{\min}(2,2,2t+1)\le4t^2+2t+1. \label{eq:gap}
\end{equation}
The quadratic coefficients differ by a factor of two. At $d=2t+1$, the inequality in Eq.~\eqref{eq:spectral} discards a contribution of $4(\ell-d)(\ell+d+1)\int\Tr A_\ell^2\,d\mu$ from each order $\ell>d$. For a family attaining the lower coefficient $2$, the sum of these contributions and the integral $\int|\nabla_S p|^2\,d\mu$ in Eq.~\eqref{eq:identity} must both be $o(d^2\int p^2\,d\mu)$ as $t$ grows. Whether a family of symmetric codes can meet both requirements remains open.

\begin{acknowledgments}
This work is supported by the Quantum Science and Technology--National Science and Technology Major Project (Grant No. 2024ZD0301000), and the National Natural Science Foundation of China (Grant No. 12275136).
\end{acknowledgments}

\end{document}

\title{Supplemental Material for ``Optimal lengths of permutation-invariant quantum codes''}

\author{Yu-Xuan Zhang}
\affiliation{School of Physics, Nankai University, Tianjin 300071, People's Republic of China}

\author{Jing-Ling Chen}
\email{chenjl@nankai.edu.cn}
\affiliation{Theoretical Physics Division, Chern Institute of Mathematics, Nankai University, Tianjin 300071, People's Republic of China}

\date{\today}

%\maketitle

\maketitle
\section{Quantum error correction and permutation-invariant codes}

Consider a system of $n$ particles, each with $q$ internal levels, with Hilbert space $\mathcal{H}=(\mathbb C^q)^{\otimes n}$. A quantum error-correcting code is a $K$-dimensional subspace $\mathcal{C}\subseteq\mathcal{H}$.

Quantum noise is described by a completely positive and trace-preserving (CPTP) map $\mathcal{N}$. Let $\{E_i\}$ denote its Kraus operators, with $i$ labeling the operators in this error set. The channel can be written as
\begin{eqnarray}
\mathcal{N}(\rho)=\sum_i E_i\rho E_i^\dagger,\qquad \sum_i E_i^\dagger E_i=\id. \label{eq:sm-noise}
\end{eqnarray}
The noise is exactly correctable on $\mathcal{C}$ if there exists a quantum channel $\mathcal{R}$ such that $\mathcal{R}[\mathcal{N}(\rho)]=\rho$ for every density operator $\rho$ supported on $\mathcal{C}$. The channel $\mathcal{R}$ is called a recovery channel, and $\mathcal{C}$ is called the code space.

Let $\{\ket{\psi_a}\}_{a=1}^K$ be an orthonormal basis of $\mathcal{C}$. For the prescribed error set $\{E_\mu\}$, the Knill--Laflamme conditions state that exact recovery exists if and only if there are constants $c_{\mu\nu}$, independent of the logical indices $a,b$, such that
\begin{eqnarray}
\bra{\psi_a}E_\mu^\dagger E_\nu\ket{\psi_b}=c_{\mu\nu}\delta_{ab} \label{eq:sm-kl}
\end{eqnarray}
for every pair of error operators $E_\mu,E_\nu$ and all $a,b$~\cite{KnillLaflamme1997}. Consequently, any noise channel whose Kraus operators lie in the linear span of $\{E_\mu\}$ is exactly correctable on $\mathcal{C}$.

The conditions also admit an equivalent matrix form. Choose an orthonormal basis $\{\ket a\}_{a=1}^K$ of the logical space $\mathbb C^K$ and define the encoding isometry $V:\mathbb C^K\to\mathcal{H}$ by $V\ket a=\ket{\psi_a}$, so that $V^\dagger V=\id_K$. Let $E$ be any linear combination of the error products $\{E_\mu^\dagger E_\nu\}$. Using $\bra aV^\dagger EV\ket b=\bra{\psi_a}E\ket{\psi_b}$ and linearity, Eq.~\eqref{eq:sm-kl} is equivalent to requiring
\begin{eqnarray}
V^\dagger EV=c_E\id_K \label{eq:sm-matrix-kl}
\end{eqnarray}
for every such $E$. Here, if $E=\sum_{\mu,\nu}\alpha_{\mu\nu}E_\mu^\dagger E_\nu$, then $c_E=\sum_{\mu,\nu}\alpha_{\mu\nu}c_{\mu\nu}$. Conversely, taking $E=E_\mu^\dagger E_\nu$ in Eq.~\eqref{eq:sm-matrix-kl} recovers the original Knill--Laflamme conditions.

For local error correction with $K\ge2$, let $t$ denote the maximum number of particles on which arbitrary errors can be corrected. By the KL conditions, correcting all such errors is equivalent to requiring Eq.~\eqref{eq:sm-matrix-kl} to hold for every operator $E$ acting on at most $2t$ particles. This leads to the code distance $d$, defined as the largest integer for which Eq.~\eqref{eq:sm-matrix-kl} holds for every operator $E$ acting on fewer than $d$ particles. A code with these parameters is denoted by $((n,K,d))_q$~\cite{KnillLaflamme1997,Grassl1997}. An operator $E$ is said to be detectable by the code if it satisfies Eq.~\eqref{eq:sm-matrix-kl}. Thus a $((n,K,d))_q$ code detects arbitrary errors acting on at most $d-1$ particles, and the maximum number of correctable errors is $t=\lfloor(d-1)/2\rfloor$.

Choose any subsystem $S$ consisting of $k<d$ particles, and let $\bar S$ denote the remaining particles. For any operator $E$ on $S$, substituting $\ket{\psi_a}=V\ket a$ and $\ket{\psi_b}=V\ket b$ into Eq.~\eqref{eq:sm-matrix-kl} gives
\begin{eqnarray}
\bra{\psi_b}(E\otimes\id_{\bar S})\ket{\psi_a}=\bra bV^\dagger(E\otimes\id_{\bar S})V\ket a=c_E\delta_{ab}. \label{eq:sm-local-matrix-elements}
\end{eqnarray}
Setting $b=a$ and using the definition of the partial trace gives $c_E=\Tr[E\,\Tr_{\bar S}\ket{\psi_a}\bra{\psi_a}]$. Since $c_E$ is independent of $a$ for every operator $E$, the reduced state $\Tr_{\bar S}\ket{\psi_a}\bra{\psi_a}$ is also independent of $a$. Denote this common reduced state by $\rho_S$. Then
\begin{eqnarray}
\Tr[E\,\Tr_{\bar S}\ket{\psi_a}\bra{\psi_b}]=\bra{\psi_b}(E\otimes\id_{\bar S})\ket{\psi_a}=\delta_{ab}\Tr[E\rho_S].
\end{eqnarray}
Since $E$ is an arbitrary operator on $S$, we obtain
\begin{eqnarray}
\Tr_{\bar S}\ket{\psi_a}\bra{\psi_b}=\delta_{ab}\rho_S,\qquad S\text{ is any subsystem of fewer than }d\text{ particles}. \label{eq:sm-reduced-kl}
\end{eqnarray}
Conversely, substituting Eq.~\eqref{eq:sm-reduced-kl} into the partial-trace identity gives Eq.~\eqref{eq:sm-local-matrix-elements}, recovering the corresponding local error-detection condition. Thus Eq.~\eqref{eq:sm-reduced-kl} is equivalent to the condition that the code has distance at least $d$.

We next consider permutation-invariant codes. Their code space lies in the completely symmetric subspace, so every code state is unchanged by any permutation of the particles~\cite{Ruskai2000,Pollatsek2004}. If $U_\pi$ denotes the particle permutation $\pi$, then
\begin{eqnarray}
\mathcal{C}\subseteq\Sym^n(\mathbb C^q),\qquad U_\pi V=V\quad\text{for every }\pi. \label{eq:sm-symmetric-code}
\end{eqnarray}
Any two subsets containing the same number of particles are related by a permutation. By permutation symmetry, their reduced operators in Eq.~\eqref{eq:sm-reduced-kl} coincide after relabeling the particles. Hence these operators depend only on the number $k$ of retained particles. We denote the common reduced state by $\rho_k$ and the partial trace over $n-k$ particles by $\Tr_{n-k}$. The error-correction condition for a permutation-invariant code then becomes
\begin{eqnarray}
\Tr_{n-k}\ket{\psi_a}\bra{\psi_b}=\delta_{ab}\rho_k,\qquad k<d. \label{eq:sm-symmetric-reduced-kl}
\end{eqnarray}

\section{Lower bound on the code length}

Fix an orthonormal bassis $\{\ket{e_\alpha}\}_{\alpha=1}^q$ of the single particle space. For any $z=(z_1,\ldots,z_q)\in\mathbb C^q$, write $\ket z=\sum_{\alpha=1}^q z_\alpha\ket{e_\alpha}$ and $\ket{z^k}=\ket z^{\otimes k}$. At the case $|z|=1$, $\ket{z^k}$ is the normalized coherent state~\cite{Arecchi1972,Perelomov1972}. Define 
\begin{eqnarray}
Q(z)=V^\dagger\ket{z^n}\bra{z^n}V, \qquad p(z)=\Tr Q(z),\qquad A(z)=Q(z)-\frac{p(z)}K\id_K. \label{eq:sm-overlaps}
\end{eqnarray}
The matrix $Q(z)$ is positive semidefinite and has rank at most one. Direct multiplication gives
\begin{eqnarray}
Q(z)^2&=&V^\dagger\ket{z^n}\bra{z^n}VV^\dagger\ket{z^n}\bra{z^n}V\nonumber\\
&=&\bra{z^n}VV^\dagger\ket{z^n}V^\dagger\ket{z^n}\bra{z^n}V\nonumber\\
&=&p(z)Q(z).
\end{eqnarray}
And therefore
\begin{eqnarray}
\Tr A(z)^2&=&\Tr Q(z)^2-\frac{2p(z)}K\Tr Q(z)+\frac{p(z)^2}{K^2}\Tr\id_K\nonumber\\
&=&p(z)^2-\frac{2p(z)^2}{K}+\frac{p(z)^2}{K}\nonumber\\
&=&\frac{K-1}{K}p(z)^2. \label{eq:sm-rank-one}
\end{eqnarray}

In the logical basis, the matrix elements of $Q(z)$ are
\begin{eqnarray}
\bra aQ(z)\ket b&=&\bra a V^\dagger\ket{z^n}\bra{z^n}V \ket b\nonumber\\
&=&\langle\psi_a|z^n\rangle\langle z^n|\psi_b\rangle \nonumber\\
&=&\bra{z^n}\bigl(\ket{\psi_b}\bra{\psi_a}\bigr)\ket{z^n}. \label{eq:sm-overlap-entries}
\end{eqnarray}
It is obvious that the factors $\langle\psi_a|z^n\rangle$ and $\langle z^n|\psi_b\rangle$ are homogeneous of degree $n$ in $z$ and $\bar z$, respectively. 
Their product therefore has total degree $2n$. The same homogeneity holds for the trace $p(z)$ and the entries of the traceless part $A(z)$. Subtracting gives
\begin{eqnarray}
\bra aA(z)\ket b&=&\bra a\left(Q(z)-\frac{p(z)}K\id_K\right)\ket b\nonumber\\
&=&\bra aQ(z)\ket b-\frac{\delta_{ab}}{K}p(z)\nonumber\\
&=&\bra aQ(z)\ket b-\frac{\delta_{ab}}{K}\Tr\bigl(V^\dagger\ket{z^n}\bra{z^n}V\bigr)\nonumber\\
&=&\bra{z^n}\bigl(\ket{\psi_b}\bra{\psi_a}\bigr)\ket{z^n}-\frac{\delta_{ab}}{K}\bra{z^n}VV^\dagger\ket{z^n}\nonumber\\
&=&\bra{z^n}\left(\ket{\psi_b}\bra{\psi_a}-\frac{\delta_{ab}}{K}VV^\dagger\right)\ket{z^n}. \label{eq:sm-traceless-overlap}
\end{eqnarray}
Taking the partial trace of the operator in parentheses in Eq.~\eqref{eq:sm-traceless-overlap} and using Eq.~\eqref{eq:sm-symmetric-reduced-kl}, we obtain
\begin{eqnarray}
\Tr_{n-k}\left(\ket{\psi_b}\bra{\psi_a}-\frac{\delta_{ab}}{K}VV^\dagger\right)&=&\delta_{ab}\rho_k-\frac{\delta_{ab}}{K}\Tr_{n-k}\left[V\left(\sum_{j=1}^K\ket j\bra j\right)V^\dagger\right]\nonumber\\
&=&\delta_{ab}\rho_k-\frac{\delta_{ab}}{K}\Tr_{n-k}\left(\sum_{j=1}^K\ket{\psi_j}\bra{\psi_j}\right)\nonumber\\
&=&\delta_{ab}\rho_k-\frac{\delta_{ab}}{K}\sum_{j=1}^K\rho_k=0,\qquad k<d. \label{eq:sm-traceless-reductions}
\end{eqnarray}

Write $z_\alpha=x_\alpha+iy_\alpha$ and take derivatives on $\mathbb C^q$.  Differentiating $\ket z$ with respect to its real coordinates gives
\begin{eqnarray}
\partial_{x_\alpha}\ket z=\sum_{\beta=1}^q\partial_{x_\alpha}(x_\beta+i y_\beta)\ket{e_\beta}=\ket{e_\alpha},\qquad \partial_{y_\alpha}\ket z=i\ket{e_\alpha}. \label{eq:sm-state-derivatives}
\end{eqnarray}
Thus, by the product rule, for $1\le k\le n$,
\begin{eqnarray}
\partial_{x_\alpha}\ket{z^k}=\sum_{j=1}^k\ket z^{\otimes(j-1)}\otimes\ket{e_\alpha}\otimes\ket z^{\otimes(k-j)},\qquad \partial_{y_\alpha}\ket{z^k}=i\,\partial_{x_\alpha}\ket{z^k}. \label{eq:sm-product-derivatives}
\end{eqnarray}
Let $\Delta$ denote the Laplacian on $\mathbb C^q$. We can notice that
\begin{eqnarray}
\Delta=\sum_{\alpha=1}^q(\partial_{x_\alpha}^2+\partial_{y_\alpha}^2)=\sum_{\alpha=1}^q(\partial_{x_\alpha}+i\partial_{y_\alpha})(\partial_{x_\alpha}-i\partial_{y_\alpha}). \label{eq:sm-laplacian}
\end{eqnarray}
We apply $\Delta$ to the matrix element in Eq.~\eqref{eq:sm-traceless-overlap}. The adjoint of Eq.~\eqref{eq:sm-product-derivatives} gives $(\partial_{x_\alpha}-i\partial_{y_\alpha})\bra{z}=0$. Thus
\begin{eqnarray}
(\partial_{x_\alpha}-i\partial_{y_\alpha})\bra aA(z)\ket b&=&(\partial_{x_\alpha}-i\partial_{y_\alpha})\left[\bra{z^n}\left(\ket{\psi_b}\bra{\psi_a}-\frac{\delta_{ab}}{K}VV^\dagger\right)\ket{z^n}\right]\nonumber\\
&=&\bra{z^n}\left(\ket{\psi_b}\bra{\psi_a}-\frac{\delta_{ab}}{K}VV^\dagger\right)\left[(\partial_{x_\alpha}-i\partial_{y_\alpha})\ket{z^n}\right]\nonumber\\
&=&2n\bra{z^n}\left(\ket{\psi_b}\bra{\psi_a}-\frac{\delta_{ab}}{K}VV^\dagger\right)\left(\ket{e_\alpha}\otimes\ket{z^{n-1}}\right). \label{eq:sm-overlap-first-derivative}
\end{eqnarray}
For the same reason,
\begin{eqnarray}
(\partial_{x_\alpha}+i\partial_{y_\alpha})(\partial_{x_\alpha}-i\partial_{y_\alpha})\bra aA(z)\ket b&=&4n^2\bra{z^{n-1}}\left[(\bra{e_\alpha}\otimes\id)\left(\ket{\psi_b}\bra{\psi_a}-\frac{\delta_{ab}}{K}VV^\dagger\right)(\ket{e_\alpha}\otimes\id)\right]\ket{z^{n-1}}. \label{eq:sm-overlap-second-derivative}
\end{eqnarray}
Summing over $\alpha$ gives
\begin{eqnarray}
\Delta\bra aA(z)\ket b&=&4n^2\bra{z^{n-1}}\left[\sum_{\alpha=1}^q(\bra{e_\alpha}\otimes\id)\left(\ket{\psi_b}\bra{\psi_a}-\frac{\delta_{ab}}{K}VV^\dagger\right)(\ket{e_\alpha}\otimes\id)\right]\ket{z^{n-1}}\nonumber\\
&=&4n^2\bra{z^{n-1}}\Tr_1\!\left(\ket{\psi_b}\bra{\psi_a}-\frac{\delta_{ab}}{K}VV^\dagger\right)\ket{z^{n-1}}. \label{eq:sm-derivative-partial-trace}
\end{eqnarray}
Notice that the right-hand side of Eq.~\eqref{eq:sm-derivative-partial-trace} has the same structure as Eq.~\eqref{eq:sm-traceless-overlap} with $n-1$ particles, since the reduced operator is again supported on the completely symmetric subspace. We can therefore repeat the calculation in Eqs.~\eqref{eq:sm-overlap-first-derivative}--\eqref{eq:sm-derivative-partial-trace}. After $n-k$ applications of $\Delta$, we obtain
\begin{eqnarray}
\Delta^{n-k}\bra aA(z)\ket b=\left(\prod_{j=k+1}^{n}4j^2\right)\bra{z^k}\Tr_{n-k}\!\left(\ket{\psi_b}\bra{\psi_a}-\frac{\delta_{ab}}{K}VV^\dagger\right)\ket{z^k},\qquad 0\le k<n, \label{eq:sm-iterated-trace}
\end{eqnarray}
where $\ket{z^0}=1$. By Eq.~\eqref{eq:sm-traceless-reductions}, the partial trace vanishes for every $k<d$. Since Eq.~\eqref{eq:sm-iterated-trace} holds for all logical indices $a,b$, we have
\begin{eqnarray}
\Delta^{n-k}A(z)=0,\qquad k=0,1,\ldots,d-1. \label{eq:sm-differential-condition}
\end{eqnarray}

Let $r=|z|$. As shown above, each entry of $A(z)$ is a homogeneous polynomial of total degree $2n$. Its restriction to the unit sphere therefore has a unique expansion in spherical harmonics of degrees $0,2,\ldots,2n$~\cite{Axler2001}. Denote the component of $A$ of degree $2\ell$ by $A_\ell$. By homogeneity,
\begin{eqnarray}
A(z)=r^{2n}\sum_{\ell=0}^n A_\ell(z/r),\qquad r>0. \label{eq:sm-harmonic-decomposition}
\end{eqnarray}
To apply $\Delta$ repeatedly, consider $r^{2m}A_\ell(z/r)$, starting with $m=n$. Since $\Delta[r^{2\ell}A_\ell(z/r)]=0$ and the remaining factor is radial, the product rule gives
\begin{eqnarray}
\Delta\!\left[r^{2m}A_\ell(z/r)\right]&=&\Delta\!\left\{r^{2(m-\ell)}\left[r^{2\ell}A_\ell(z/r)\right]\right\}\nonumber\\
&=&\left(\Delta r^{2(m-\ell)}\right)r^{2\ell}A_\ell(z/r)+2\nabla r^{2(m-\ell)}\cdot\nabla\!\left[r^{2\ell}A_\ell(z/r)\right]+r^{2(m-\ell)}\Delta\!\left[r^{2\ell}A_\ell(z/r)\right]\nonumber\\
&=&4(m-\ell)(m+\ell+q-1)r^{2m-2}A_\ell(z/r). \label{eq:sm-harmonic-contraction}
\end{eqnarray}
Notice that the right-hand side of Eq.~\eqref{eq:sm-harmonic-contraction} is proportional to the original term with $m$ replaced by $m-1$. Starting with $m=n$, we can therefore apply the same formula $n-k$ times. Setting $r=1$ and summing over the components in Eq.~\eqref{eq:sm-harmonic-decomposition}, we obtain
\begin{eqnarray}
\Delta^{n-k}A(z)&=&\sum_{\ell=0}^n\left[\prod_{m=k+1}^n4(m-\ell)(m+\ell+q-1)\right]A_\ell(z)\nonumber\\
&=&\sum_{\ell=0}^k\left[\prod_{m=k+1}^n4(m-\ell)(m+\ell+q-1)\right]A_\ell(z),\qquad 0\le k<n. \label{eq:sm-low-harmonics}
\end{eqnarray}
By Eq.~\eqref{eq:sm-differential-condition}, the left-hand side of Eq.~\eqref{eq:sm-low-harmonics} vanishes whenever $k<d$. At $k=0$, comparison with the right-hand side gives $A_0=0$. Making the same comparison for $k=1,\ldots,d-1$ in turn and noting that the coefficient of $A_k$ is positive, we obtain
\begin{eqnarray}
A_0=\cdots=A_{d-1}=0,\qquad A(z)=\sum_{\ell=d}^n A_\ell(z),\qquad |z|=1. \label{eq:sm-harmonic-condition}
\end{eqnarray}

We now use Eq.~\eqref{eq:sm-harmonic-condition} to control the integral of the squared gradient of $A$ on the unit sphere. Let $\nabla_S$ and $\Delta_S$ denote the gradient and Laplacian on $S^{2q-1}$, and let $d\mu$ be its uniform probability measure. The squared gradient is defined as $\Tr|\nabla_S A|^2=\sum_{a,b}|\nabla_S A_{ab}|^2$~\cite{Jost2017}. In polar coordinates, the Euclidean Laplacian can be decomposed as
\begin{eqnarray}
\Delta=\partial_r^2+\frac{2q-1}{r}\partial_r+\frac{1}{r^2}\Delta_S. \label{eq:sm-polar-laplacian}
\end{eqnarray}
Applying this expression to the harmonic polynomial $r^{2\ell}A_\ell(z/r)$ and setting $r=1$, we obtain
\begin{eqnarray}
0=\left.\Delta\!\left[r^{2\ell}A_\ell(z/r)\right]\right|_{r=1}&=&\left.\left[\left(\partial_r^2 r^{2\ell}+\frac{2q-1}{r}\partial_r r^{2\ell}\right)A_\ell(z/r)+\frac{r^{2\ell}}{r^2}(\Delta_S A_\ell)(z/r)\right]\right|_{r=1}\nonumber\\
&=&4\ell(\ell+q-1)A_\ell(z)+\Delta_S A_\ell(z). \label{eq:sm-harmonic-spectrum}
\end{eqnarray}
Since $A$ is Hermitian and its harmonic decomposition is unique, each $A_\ell$ is Hermitian. By orthogonality of spherical harmonics, $\int\Tr(A_jA_\ell)\,d\mu=0$ for $j\ne\ell$. Integrating $\Tr|\nabla_S A|^2$ over the unit sphere by parts and using Eq.~\eqref{eq:sm-harmonic-spectrum}, we obtain
\begin{eqnarray}
\int\Tr|\nabla_S A|^2\,d\mu&=&\sum_{a,b}\int|\nabla_S A_{ab}|^2\,d\mu\nonumber\\
&=&\sum_{a,b}\int\left[\operatorname{div}_S\!\left(\overline{A_{ab}}\,\nabla_S A_{ab}\right)-\overline{A_{ab}}\,\Delta_S A_{ab}\right]\,d\mu\nonumber\\
&=&-\sum_{a,b}\int\overline{A_{ab}}\,\Delta_S A_{ab}\,d\mu=-\int\Tr(A\Delta_S A)\,d\mu\nonumber\\
&=&-\sum_{\ell=d}^n\int\Tr(A_\ell\Delta_S A_\ell)\,d\mu=4\sum_{\ell=d}^n\ell(\ell+q-1)\int\Tr A_\ell^2\,d\mu\nonumber\\
&\ge&4d(d+q-1)\int\Tr A^2\,d\mu\nonumber\\
&=&4\frac{K-1}{K}d(d+q-1)\int p^2\,d\mu. \label{eq:sm-gradient-energy}
\end{eqnarray}
In the last two steps, we use $\ell\ge d$ from Eq.~\eqref{eq:sm-harmonic-condition}, $\Tr A_\ell^2\ge0$, and Eq.~\eqref{eq:sm-rank-one}.

For the upper bound, we first compute the Euclidean squared gradient of $Q$. Pairing the two differential factors in Eq.~\eqref{eq:sm-laplacian} under the trace and using Eq.~\eqref{eq:sm-product-derivatives}, we obtain
\begin{eqnarray}
\Tr|\nabla Q|^2&=&\sum_{\alpha=1}^q\Tr\!\left[(\partial_{x_\alpha}Q)^2+(\partial_{y_\alpha}Q)^2\right]\nonumber\\
&=&\sum_{\alpha=1}^q\Tr\!\left\{\left[(\partial_{x_\alpha}-i\partial_{y_\alpha})Q\right]\left[(\partial_{x_\alpha}+i\partial_{y_\alpha})Q\right]\right\}\nonumber\\
&=&\sum_{\alpha=1}^q\Tr\!\left\{V^\dagger\left[(\partial_{x_\alpha}-i\partial_{y_\alpha})\ket{z^n}\right]\bra{z^n}VV^\dagger\ket{z^n}\left[(\partial_{x_\alpha}+i\partial_{y_\alpha})\bra{z^n}\right]V\right\}\nonumber\\
&=&\bra{z^n}VV^\dagger\ket{z^n}\sum_{\alpha=1}^q\left[(\partial_{x_\alpha}+i\partial_{y_\alpha})\bra{z^n}\right]VV^\dagger\left[(\partial_{x_\alpha}-i\partial_{y_\alpha})\ket{z^n}\right]\nonumber\\
&=&p\Delta p. \label{eq:sm-euclidean-energy}
\end{eqnarray}
Here the cross terms cancel under the trace.

We substitute $A=Q-p\id_K/K$ into the left-hand side of Eq.~\eqref{eq:sm-gradient-energy}. At $r=1$, homogeneity gives $\partial_r Q=2nQ$ and hence $\Tr[(\partial_r Q)^2]=4n^2p^2$, while Eq.~\eqref{eq:sm-polar-laplacian} applied to $p$ gives $\Delta p=\Delta_S p+4n(n+q-1)p$. Thus
\begin{eqnarray}
\int\Tr|\nabla_S A|^2\,d\mu&=&\int\Tr\!\left|\nabla_S Q-\frac{\nabla_S p}{K}\id_K\right|^2\,d\mu\nonumber\\
&=&\int\left[\Tr|\nabla_S Q|^2-\frac{2}{K}\nabla_S(\Tr Q)\cdot\nabla_S p+\frac{\Tr\id_K}{K^2}|\nabla_S p|^2\right]d\mu\nonumber\\
&=&\int\left[\Tr|\nabla_S Q|^2-\frac{1}{K}|\nabla_S p|^2\right]d\mu\nonumber\\
&=&\int\left[\Tr|\nabla Q|^2-\Tr\!\left[(\partial_r Q)^2\right]-\frac{1}{K}|\nabla_S p|^2\right]d\mu\nonumber\\
&=&\int\left\{p\left[\Delta_S p+4n(n+q-1)p\right]-4n^2p^2-\frac{1}{K}|\nabla_S p|^2\right\}d\mu\nonumber\\
&=&4n(q-1)\int p^2\,d\mu-\frac{K+1}{K}\int|\nabla_S p|^2\,d\mu. \label{eq:sm-gradient-identity}
\end{eqnarray}
where the last equality uses $\int p\Delta_S p\,d\mu=-\int|\nabla_S p|^2\,d\mu$.  Comparing Eqs.~\eqref{eq:sm-gradient-energy} and \eqref{eq:sm-gradient-identity} gives
\begin{eqnarray}
4\left[n(q-1)-\frac{K-1}{K}d(d+q-1)\right]\int p^2\,d\mu\ge\frac{K+1}{K}\int|\nabla_S p|^2\,d\mu. \label{eq:sm-length-remainder}
\end{eqnarray}
If the integral on the right were zero, $p$ would be constant on the unit sphere. Writing this constant as $c$, homogeneity gives
\begin{eqnarray}
\bra{z^n}VV^\dagger\ket{z^n}=c|z|^{2n}=c\langle z^n|z^n\rangle,\qquad z\in\mathbb C^q. \label{eq:sm-constant-overlap}
\end{eqnarray}
For arbitrary $u,v\in\mathbb C^q$, set $z=u+e^{i\theta}v$ in Eq.~\eqref{eq:sm-constant-overlap}. The term proportional to $e^{in\theta}$ comes from taking $e^{i\theta}\ket v$ in every ket factor and $\bra u$ in every bra factor. Comparing its coefficient on both sides gives
\begin{eqnarray}
\bra{u^n}VV^\dagger\ket{v^n}=c\langle u^n|v^n\rangle. \label{eq:sm-coherent-matrix-elements}
\end{eqnarray}
Since $u$ and $v$ can be chosen independently, Eq.~\eqref{eq:sm-coherent-matrix-elements} gives $VV^\dagger=c\id$ on this subspace. As $VV^\dagger$ is a nonzero projector, $c=1$ and hence $\mathcal{C}=\operatorname{Sym}^n(\mathbb C^q)$.

Now choose $u$ and $v$ to be orthogonal unit vectors. Both $\ket{u^n}$ and $\ket{v^n}$ would be code states, with distinct one-particle reduced states $\ket u\bra u$ and $\ket v\bra v$, respectively. For $d\ge2$, Eq.~\eqref{eq:sm-symmetric-reduced-kl} requires these reduced states to be equal. This contradiction gives $\int|\nabla_S p|^2\,d\mu>0$, so Eq.~\eqref{eq:sm-length-remainder} yields
\begin{eqnarray}
n(q-1)>\frac{K-1}{K}d(d+q-1),\qquad q,K,d\ge2. \label{eq:sm-strict-length}
\end{eqnarray}

\begin{remark}
\textcolor{blue}{The quadratic bound for qubits.} For one logical qubit encoded in $n$ physical qubits, $K=q=2$. Since $n$ and $d(d+1)/2$ are integers, Eq.~\eqref{eq:sm-strict-length} gives
\begin{eqnarray}
n\ge\frac{d(d+1)}{2}+1,\qquad d\ge2. \label{eq:sm-qubit-quadratic}
\end{eqnarray}
Correcting $t\ge1$ arbitrary errors requires $d\ge2t+1$, giving the quadratic lower bound $n\ge2t^2+3t+2$ on the code length.

At distance two, Eq.~\eqref{eq:sm-qubit-quadratic} rules out lengths below four. At distance three, it rules out lengths below seven. Thus the four-qubit code of Hagiwara and Nakayama~\cite{Hagiwara2020} and the seven-qubit code of Pollatsek and Ruskai~\cite{Pollatsek2004} attain the minimum lengths.

At length nineteen, the bound also determines the maximum distance. A distance of six or greater would require at least twenty-two qubits, while the nineteen-qubit code of Aydin, Alekseyev, and Barg~\cite{Aydin2024} attains distance five. $\blacksquare$
\end{remark}

\section{Construction of the length upper bound}
\label{sec:sm-construction}

Consider a $K$-dimensional code of distance $D$ on $r$ qubits. We encode each of these qubits using a code of distance $s$ in the completely symmetric subspace of $m$ qubits. We call the first code the outer code and the second the inner code.

After these two stages of encoding, we obtain $r$ blocks of $m$ qubits each, for a total of $n=mr$ qubits. The encoded state is permutation invariant within each block. Let $\ket{D_v^m}$ denote the normalized Dicke state of $m$ qubits with $v$ excitations~\cite{Dicke1954}. For block $j$, denote the number of excitations by $v_j$. The two levels in the corresponding Dicke state $\ket{D_{v_j}^m}$ thus have occupations $m-v_j$ and $v_j$, respectively. The embedding $J$ into $\Sym^n(\mathbb C^q)$ can then be given on products of Dicke states by
\begin{eqnarray}
J\left(\bigotimes_{j=1}^r\ket{D_{v_j}^m}\right)=\ket{m-v_1,v_1,\ldots,m-v_r,v_r,0,\ldots,0}. \label{eq:sm-occupation-map}
\end{eqnarray}
The right-hand side is the normalized symmetric state with the indicated occupations. We also observe that the occupations $v_j$ and $m-v_j$ occur in pairs among the $q$ levels, so $2r\le q$. Different occupation lists give orthogonal states, and thus $J$ is an isometry. If $V_{\rm in}$ denotes the inner encoding isometry, the final codeword corresponding to an outer codeword $\ket\phi$ is $JV_{\rm in}^{\otimes r}\ket\phi$.

Consider an arbitrary operator on $w$ of the $n$ particles. By permutation invariance, we may take these to be the first $w$ particles. By linearity, it suffices to consider $E=\ket{\alpha_1\cdots\alpha_w}\bra{\beta_1\cdots\beta_w}\otimes\id$. For two symmetric $n$-particle states $\ket{\Psi}$ and $\ket{\Phi}$, we have
\begin{eqnarray}
\bra{\Psi}E\ket{\Phi}&=&\bra{\Psi}\left(\ket{\alpha_1\cdots\alpha_w}\otimes\id\right)\left(\bra{\beta_1\cdots\beta_w}\otimes\id\right)\ket{\Phi}\nonumber\\
&=&\frac{1}{(n)_w}\bra{\Psi}a_{\alpha_1}^\dagger\cdots a_{\alpha_w}^\dagger a_{\beta_w}\cdots a_{\beta_1}\ket{\Phi}, \label{eq:sm-symmetric-error}
\end{eqnarray}
where $(n)_w=n(n-1)\cdots(n-w+1)$ and $a_\beta$ denotes the annihilation operator for level $\beta$. The second line follows by applying $a_\beta\ket{\Phi_k}=\sqrt{k}(\bra{\beta}\otimes\id)\ket{\Phi_k}$ successively on the ket and its adjoint on the bra.

In Eq.~\eqref{eq:sm-symmetric-error}, take $\ket{\Psi}=JV_{\rm in}^{\otimes r}\ket{a_1\cdots a_r}$ and $\ket{\Phi}=JV_{\rm in}^{\otimes r}\ket{b_1\cdots b_r}$, where $\ket{a_1\cdots a_r}$ and $\ket{b_1\cdots b_r}$ are product basis states of the outer qubits. Let $w_j$ denote the number of particles on which $E$ acts in block $j$, and let $E_j$ denote the corresponding matrix unit. Applying Eq.~\eqref{eq:sm-symmetric-error} within each block, with $(n,w)$ replaced by $(m,w_j)$, gives
\begin{eqnarray}
\bra{\Psi}E\ket{\Phi}&=&\bra{a_1\cdots a_r}(JV_{\rm in}^{\otimes r})^\dagger E(JV_{\rm in}^{\otimes r})\ket{b_1\cdots b_r}\nonumber\\
&=&\frac{1}{(n)_w}\prod_{j=1}^r\left[(m)_{w_j}\bra{a_j}V_{\rm in}^\dagger E_jV_{\rm in}\ket{b_j}\right]. \label{eq:sm-block-elements}
\end{eqnarray}
Comparing matrix elements in the product basis, we obtain
\begin{eqnarray}
(JV_{\rm in}^{\otimes r})^\dagger E(JV_{\rm in}^{\otimes r})=\frac{\prod_{j=1}^r(m)_{w_j}}{(n)_w}\bigotimes_{j=1}^r\left(V_{\rm in}^\dagger E_jV_{\rm in}\right), \label{eq:sm-block-error}
\end{eqnarray}
where we take $E_j=\id$ and $(m)_0=1$ when $w_j=0$.

Each block encodes one outer qubit. The inner code detects any error on fewer than $s$ particles in a block. To affect $D$ outer qubits, an error must therefore act on at least $s$ particles in each of $D$ blocks. If $w<sD$, the product in Eq.~\eqref{eq:sm-block-error} affects fewer than $D$ outer qubits, so the outer code detects it. By linearity, the embedded code detects every such error and has distance at least $sD$.

For logical dimension $\kappa\ge2$, Ouyang's construction gives a symmetric code on $m=(\kappa-1)s^2$ qubits with distance at least $s$~\cite{Ouyang2014,Ouyang2017}. Let $c_j$ be the coefficient of $x^j$ in $(1+x+\cdots+x^{\kappa-1})^s$. The codewords are
\begin{eqnarray}
\ket{b_L}=\frac{1}{\sqrt{\kappa^{s-1}}}\sum_{\substack{0\le j\le(\kappa-1)s\\j\equiv b\ ({\rm mod}\ \kappa)}}\sqrt{c_j}\,\ket{D_{sj}^m},\qquad b=0,1,\ldots,\kappa-1. \label{eq:sm-inner-code}
\end{eqnarray}
Taking $\kappa=2$ for each inner block gives $m=s^2$ and hence $n=rs^2$.

For fixed $K$, the binary stabilizer-code existence bound gives codes of dimension at least $K$ and distance $D(r)\ge cr$ for every length $r\ge r_0$, where $c>0$ and $r_0$ depend only on $K$~\cite{Calderbank1998}. We use a $K$-dimensional subspace as the outer code. For $q\ge2r_0$, choose
\begin{eqnarray}
r=\min\{\lfloor q/2\rfloor,\lceil d/c\rceil+r_0\},\qquad s=\lceil d/D(r)\rceil. \label{eq:sm-block-choice}
\end{eqnarray}
Then $2r\le q$ and $sD(r)\ge d$. If $r=\lceil d/c\rceil+r_0$, then $D(r)\ge d$, so $s=1$ and $n=r=O_K(d)$. Otherwise $(q-1)/2\le r=\lfloor q/2\rfloor\le\lceil d/c\rceil+r_0$, giving
\begin{eqnarray}
n=rs^2&\le&r\left(\frac{d}{cr}+1\right)^2=\frac{d^2}{c^2r}+\frac{2d}{c}+r\nonumber\\
&\le&\frac{2d^2}{c^2(q-1)}+\frac{3d}{c}+r_0+1. \label{eq:sm-outer-length}
\end{eqnarray}

For $2\le q<2r_0$, use Eq.~\eqref{eq:sm-inner-code} directly on two of the $q$ levels. Taking $\kappa=K$ and $s=d$ gives length $(K-1)d^2\le 2r_0(K-1)d^2/(q-1)$. Combining the two ranges of $q$, we obtain
\begin{eqnarray}
n_{\min}(q,K,d)\le C_K\left(d+\frac{d^2}{q-1}\right),\qquad q,d\ge2, \label{eq:sm-length-upper}
\end{eqnarray}
where $C_K$ depends only on $K$. Together with the lower bound in Eq.~\eqref{eq:sm-strict-length}, this gives $n_{\min}(q,K,d)=\Theta_K(d+d^2/(q-1))$.